\documentclass[aps,nofootinbib,noshowpacs,showkeys,preprintnumbers,amsmath,amssymb]{revtex4}
\usepackage{graphicx,color}
\usepackage{graphics}
\usepackage{rotating}
\usepackage{amssymb}

\usepackage{color}
\usepackage{xcolor}
\usepackage{epsfig}
\usepackage{dcolumn}% Align table columns on decimal point
\usepackage{bm}% bold math
\usepackage{multirow}

\def\be{\begin{equation}}
\def\ee{\end{equation}}
\def\ba{\begin{eqnarray}}
\def\ea{\end{eqnarray}}
\def\bea{\begin{eqnarray}}
\def\eea{\end{eqnarray}}
\def\bes{\begin{subequations}}
\def\ees{\end{subequations}}
\def\bear{\begin{array}}
\def\eear{\end{array}}

\newcommand{\A}{{\mathcal{A}}}
\newcommand{\tA}{{\widetilde {\mathcal{A}}}}
\newcommand{\ta}{{\widetilde a}}

\newcommand{\tal}{{\widetilde \alpha}}

\newcommand{\ts}{{\widetilde s}}

\newcommand{\tK}{{\widetilde K}}

\newcommand{\tcH}{{\widetilde {\cal H}}}

\newcommand{\cC}{{\cal C}}
\newcommand{\tcC}{{\widetilde {\cal C}}}
\newcommand{\cG}{{\cal G}}
\newcommand{\cO}{{\cal O}}

\newcommand{\tk}{{\widetilde k}}

\begin{document}
%\preprint{USM-TH-xxx}

\title{Generalisation of renormalisation scale invariant resummation methods} 
\author{Gorazd Cveti\v{c}$^a$}
\email{gorazd.cvetic@proton.me}
\author{Reinhart K\"ogerler$^b$}
\email{koeg@physik.uni-bielefeld.de}
\affiliation{$^a$Department of Physics, Universidad T{\'e}cnica Federico Santa Mar{\'\i}a, Avenida España 1680, Valpara{\'\i}so, Chile} 
\affiliation{$^b$Department of Physics, Universit\"at Bielefeld, 33501 Bielefeld, Germany}

\date{\today}

\begin{abstract}
We consider a quantity ${\cal G}(z)$ that is a sum over an infinite set of linearly independent functions $s_{n+1}(z)$ ($n=0,1,\ldots$), where $z$ can be considered as a kind of coupling of a theory. The sum can be (asymptotically) divergent. We assume that we can introduce a (dimensionless) parameter $\kappa$, which we call the renormalisation scale parameter, such that: (1) the running of the coupling $z(\kappa)$ with $\kappa$ is determined by a given (and otherwise arbitrary) beta function $\beta(z)$; (2) the quantity ${\cal G}(z(\kappa))$ is independent of $\kappa$; and (3) the $\kappa$-dependence of the functions $s_{n+1}(z(\kappa))$ follows a plausible (linear) hierarchical structure. Under these assumptions, we rearrange the functions $s_{n+1}(z)$ into a more convenient basis ${\widetilde s}_{n+1}(z)$ and construct $\kappa$-independent resummations based on truncated series in $s_{n+1}(z)$ [$\leftrightarrow {\widetilde s}_{n+1}(z)$]. We then point out QCD observables ${\cal G}(z(\kappa))$ as a special case of the described framework.
\end{abstract}

\maketitle

\section{Introduction}
\label{sec:intr}

In various areas of physics we encounter physical (i.e., measurable) quantities, denoted here generically as $\cG$, that can be calculated as certain perturbation series in specific functions $s_{n+1}(z)$ of a coupling parameter $z$, i.e., as $\cG(z)=\sum \cC_n s_{n+1}(z)$ ($n \geq 0$).
Several versions of these functions $s_{n+1}(z)$ have been considered. Among them is the standard case of power series, i.e., $s_{n+1}(z)=z^{n+1}$. Other examples are certain logarithmic derivatives $\propto (d/d \ln \kappa)^n z(\kappa)$) or series of orthogonal polynomials (Legendre, Chebyshev,....).
In all cases,
these series could be convergent or, often, they are asymptotically divergent and should then be truncated at its smallest term in direct (naive) evaluation.
In any realistic case, only a finite number of terms are available due to practical reasons.

In this work, we try to formulate some possibly minimal conditions that such a series has to fulfill, in order to construct subsequently an adequate resummation method, i.e., a method of evaluation of $\cG(z)$ that is based on an available {\it truncated\/} series ($n \leq 2 N-1$).
We thereby take into account a further complication. Namely, we assume that by calculating the physical quantity within a given theoretical framework one introduces an unphysical auxiliary parameter.
This is necessary, e.g., within any quantum field description, where -- due to the necessity of renormalising the bare parameters (for controlling and taming formal infinities) -- one has to introduce an artificial renormalisation scale parameter (we call it $\kappa$), with the consequence that all the ingredients of the perturbation series (both $z$ and $\cC_n$) become $\kappa$-dependent.
Specifically, therefore, we assume:
(1) The ``running'' coupling $z(\kappa)$ depends on this parameter $\kappa$ in a general way, i.e., with a specific but otherwise general (multiply differentiable) beta-function $\beta(z)$. (2) The physical quantity $\cG(z(\kappa)) = \sum \cC_n(\kappa) s_{n+1}(z(\kappa))$ is, on the other hand, independent of this auxiliary parameter $\kappa$. (3) For the functions $s_{n+1}(z(\kappa))$ appearing in the expansion, we assume that they have a plausible ``hierarchical'' $\kappa$-dependence, i.e., $[d s_{n+1}(z(\kappa))/(d \ln \kappa)] = \cO(s_{n+2})$, and $\cO(s_{n+2})$ stands here for a linear combination of the higher order functions $s_{n+k}(z)$ ($k=2,3,\ldots$). 

Based on these three assumptions, we construct an algorithm that evaluates the considered physical quantity $\cG(z(\kappa))$ on the basis of knowledge of its truncated series with even number of terms ($n=0,1,\ldots, 2 N -1$). We notice that the truncated series is $\kappa$-dependent, due to truncation. Yet we know that the true full quantity should be $\kappa$-independent and finite. So it is desirable to have an algorithm that: (a) gives a resummation (an approximant) $\cG^{[N/N]}(z(\kappa))$ that is also $\kappa$-independent; (b) and the sequence of these approximants (with increasing $N$) is numerically convergent, in contrast to the (asymptotically) divergent full series $\cG(z(\kappa)) = \sum \cC_n(\kappa) s_{n+1}(z(\kappa))$. Of course, the approximant $\cG^{[N/N]}(z(\kappa))$ has to fulfill also the basic approximant condition of order $2 N$, namely, that when $\cG^{[N/N]}(z(\kappa))$ is reexpanded in functions $s_{n+1}(z(\kappa))$, it correctly reproduces the first $2 N$ terms of the (truncated) series on which it was based.

The algorithm is partly motivated by a specific method of resummation of asymptotically divergent perturbation series in Quantum Chromodynamics (QCD), constructed in our previous works for spacelike QCD observables $\cG={\cal D}(Q^2)$: First, it was constructed for power series in the perturbative couplings $z(\kappa) \propto a(\kappa Q^2) \equiv \alpha_s(\kappa Q^2)/\pi$ (and $s_{n+1}(z)=z^{n+1}$)
\cite{RespQCDa,RespQCDb} which, unfortunately, have the practical problem of Landau singularities (i.e., are singular at low $\kappa$).\footnote{
The one-loop version of this approach reduces to the diagonal Pad\'e approximant in $z$ \cite{GardiPA}.} 
They were then extended to couplings $z(\kappa) \propto \A(\kappa Q^2)$ that are free from Landau singularities (we call them holomorphic couplings) \cite{ResAQCDa,ResAQCDb}.\footnote{The analogs of the integer powers $a(\kappa Q^2)^{n+1}$ for the holomorphic QCD (AQCD), $\A_{n+1}(\kappa Q^2)$, and the logarithmic derivatives $\tA_{n+1}(\kappa Q^2) \propto (d/d \ln \kappa)^n \A(\kappa Q^2)$, had been constructed and related with each other earlier in \cite{CV12}.}
Further, the evaluation was then extended to QCD perturbation series in noninteger powers, $s_{n+1}(z)= z^{n+\nu_0} \propto a(\kappa Q^2)^{n+\nu_0}$ ($0 < \nu_0 < 1$) and applied also to frameworks with holomorphic couplings, Ref.~\cite{JPG2026} (Appendix D there); in the case of the use of holomorphic couplings, $z(\kappa) \propto \A(\kappa Q^2)$, the corresponding analogs of noninteger powers, $s_{n+1}(z) \propto \A_{n+\nu_0}(\kappa Q^2)$ were reorganised in extended logarithmic derivatives $\ts_{n+1}(z) = \tA_{n+ \nu_0}(\kappa Q^2)$ that had been constructed previously in \cite{GCAK}.

In the present work, we do not delve into the specific practical problem of Landau singularities encountered in the perturbative QCD, and into the solution to that problem. Rather, we construct here a resummation method in a general framework with certain $\kappa$-invariance of the physical quantities, without specifying a solution to the possible technical problems with (Landau-type) singularities that might appear at low (or high) values of $\kappa$. Only as an aside, we will mention where in the algorithm such problems can be addressed (namely in the ``holomoprhisation'' or ``analytisation'' of the function $\ts_1(z)$).

In Section \ref{sec:basic} we mathematically formulate the three conditions mentioned earlier. In Section \ref{sec:res} we present and explain the construction algorithm for the mentioned approximants $\cG^{[N/N]}(z(\kappa))$. The proofs of the four Theorems formulated in that Section are given in Appendices \ref{app:T1}, \ref{app:T2}, \ref{app:T3} and \ref{app:T4}. In Section \ref{sec:ex} we briefly present specific cases for these kind of approximants in QCD. In Section \ref{sec:concl} we then present the conclusions and mention possibilities of future applications beyond QCD.

\section{The basic assumptions}
\label{sec:basic}

We start with a given quantity $\cG(z)$ that depends on a coupling $z$ ($z$ can be, in general, complex) and can be represented as a sum over an infinite set of linearly independent functions $s_{n+1}(z)$
\be
\cG(z) = \sum_{n=0}^{\infty} \cC_n s_{n+1}(z).
\label{Go1} \ee
We assume:
\begin{enumerate}
\item
  We can introduce a dependence of the coupling $z$ on an unphysical (dimensionless) parameter $\kappa$ such that\footnote{We will name $\kappa$ a (dimensionless) renormalisation scale (RScl) parameter.}
\be
\frac{d z(\kappa)}{d \ln \kappa} = \beta(z(\kappa)),
\label{beta} \ee
where $\beta(z)$ is a given (or: chosen) differentiable holomorphic function of $z$.
\item
The considered quantity $\cG(z)$, Eq.~(\ref{Go1}), is independent of\footnote{
We will call $\cG$ observable.}
$\kappa$  
\be
\frac{d \cG(z(\kappa))}{d \ln \kappa} = 0.
\label{kapindep} \ee
\item
  In addition, we make the (plausible) assumption that there is formally a hierarchy of terms in the sum Eq.~(\ref{Go1}), $s_1 > s_2 > \ldots$, and that this hierarchy is reflected also in the $\kappa$-dependence of these functions $s_{n+1}(z(\kappa))$, namely
\end{enumerate}
\be
\frac{d}{d \ln \kappa} s_{n+1}(z(\kappa)) = \cO(s_{n+2}).
\label{dsgen} \ee
This can be expressed more specifically as
  \bes
\label{dsnall}
\bea
\frac{d}{d \ln \kappa} s_1 &=& - \tK_{02} \; s_2 - \tK_{03} \; s_3 - \tK_{04} \; s_4 -\ldots -\tK_{0,n+1} \; s_{n+1} - \tK_{0,n+2} \; s_{n+2} - \ldots,
\label{ds1} \\
\frac{d}{d \ln \kappa} s_2 &=& - \tK_{12} \; s_3 - \tK_{13} \; s_4 -\ldots -\tK_{1,n} \; s_{n+1} - \tK_{1,n+1} \; s_{n+2} - \ldots,
\label{ds2} \\
\frac{d}{d \ln \kappa} s_3 &=& - \tK_{22} \; s_4 -\ldots -\tK_{2,n-1} \; s_{n+1} - \tK_{2,n} \; s_{n+2} - \ldots,
\label{ds3} \\
\ldots & = & \ldots
\nonumber\\
\frac{d}{d \ln \kappa} s_n &=& -\tK_{n-1,2} \; s_{n+1} - \tK_{n-1,3} \; s_{n+2} - \ldots,
\label{dsn} \\
\frac{d}{d \ln \kappa} s_{n+1} &=& -\tK_{n,2} \; s_{n+2} - \ldots,
\label{dsn1}
\eea \ees
where $\tK_{ij}$ are constants ($z$-independent).  
The $\kappa$-dependence of the functions $s_{n+1}(z(\kappa))$, Eqs.~(\ref{dsnall}), together with the $\kappa$-independence of the sum $\cG(z(\kappa))$, Eq.~(\ref{kapindep}), then implies a specific $\kappa$-dependence of the coefficients $\cC_n(\kappa)$
 \be
\cG(z(\kappa)) = \sum_{n=0}^{\infty} \cC_n(\kappa) \; s_{n+1}(z(\kappa)),
\label{Go2} \ee
which will be discussed in the next Section.

\section{Resummation}
\label{sec:res}

The idea of resummation (evaluation) of the quantity $\cG(z)$ of the previous Section is the following: If we have available (i.e., we know) only the first $2 N$ terms in the series, i.e., we know the truncated series 
\be
\cG^{[2 N]}(z(\kappa)) \equiv \sum_{n=0}^{2 N -1} \cC_n(\kappa) \; s_{n+1}(z(\kappa)),
\label{G2N} \ee
then, due to the truncation, this truncated series is not $\kappa$-independent
\be
\frac{d}{d \ln \kappa} \cG^{[2 N]}(z(\kappa)) = \cO(s_{2 N+1}) \not= 0.
\label{kapdepG2N} \ee
Since we also know that the entire sum $\cG(z(\kappa))$ is $\kappa$-independent, Eq.~(\ref{kapindep}), then it is desirable to have a resummation approximant $\cG^{[N/N]}(z(\kappa))$, based on the knowledge  of the truncated series $\cG^{[2 N]}(z(\kappa))$, that shares this property of $\kappa$-independence with the true (and unknown) full sum $\cG(z(\kappa))$
\bes
\label{GNNprop}
\bea
\frac{d}{d \ln \kappa} \cG^{[N/N]}(z(\kappa)) & = & 0,
\label{kapdepGNN} \\
\cG(z(\kappa)) - \cG^{[N/N]}(z(\kappa)) = \cO(s_{2 N +1}),
\label{apprprop} \eea \ees
where the second relation, Eq.~(\ref{apprprop}), is the general condition for the approximant of order $2 N$. Stated otherwise, reexpansion of the (sought-after) approximant $\cG^{[N/N]}(z(\kappa))$ in the functions $s_{n+1}$ must reproduce the first $2 N$ terms $\cC_n(\kappa) s_{n+1}(z(\kappa))$ of the sum $\cG(z(\kappa))$.

In order to proceed to the construction of such an approximant $\cG^{[N/N]}$, we first notice that the relatively complicated $\kappa$-dependence of the functions $s_{n+1}(z(\kappa))$, Eqs.~(\ref{dsnall}), implies an even more complicated $\kappa$-dependence of the coefficients $\cC_n(\kappa)$. To avoid these complications, we define a new set of functions $\ts_{n+1}(z(\kappa))$, where each $\ts_{n+1}$ is a linear combination of $s_{n+k}$ ($k=1,2,\ldots$), such that the $\kappa$-dependence of the new functions $\ts_{n+1}$ is simpler, namely $d \ts_{n+1}/d \ln \kappa \propto \ts_{n+2}$. For later convenience, the redefinition will be carried out such that the factor of proportionality is $-(n+1)$, i.e., we demand
\be
\frac{d}{d \ln \kappa} \ts_{n+1} = - (n+1) \; \ts_{n+2}.
\label{dtsn} \ee
For that, it turns out that we can define as the first new function $\ts_1$ the original function $s_1$ itself; or we can define it with additional ``higher'' order corrections $s_2, s_3,\ldots$, i.e., we set
\bea
\ts_1(z) \equiv \tcH(z) &=& s_1(z) + \alpha_{12} \; s_2(z) + \alpha_{13} \; s_3(z) + \ldots,
\label{ts1} \eea
where the coefficients $\alpha_{1k}$ ($k=2,3,\ldots$) are in principle arbitrary.
We define the other functions $\ts_{n+1}$ via the above first function $\tcH(z)$ as
\be
\ts_{n+1}(z(\kappa)) \equiv \frac{(-1)^n}{n!} \left( \frac{d}{d \ln \kappa} \right)^n \tcH(z(\kappa)) \qquad (n=0,1,\ldots).
\label{tsn} \ee

As an aside, we mention that if the coupling $z(\kappa)$ possesses Landau singularities (at low or high $\kappa$), then the entire framework can be reformulated with a new coupling $z(\kappa)$ that is free from those singularities (``holomorphic''), and the first reorganised function $\ts_1(z)$ in Eq.~(\ref{ts1}) can also be redefined consistently in such a way [if $s_1(z)=z$, then $\ts_1(z)=z$ is already holomorphic with the new $z$]. All the functions $\ts_{n+1}(z)$ defined in Eq.~(\ref{tsn}) are then automatically holomorphic because the functional on the right-hand side acting on $\ts_1 \equiv \tcH$ is linear in that function, and they are true analogs of their (nonholomorphic) predecessors.\footnote{Stated otherwise, by making $z$ and $\ts_1(z) \equiv \tcH(z)$ (consistently) holomorphic, all the other functions $\ts_{n+1}(z)$ become automatically and consistently holomorphic.} For the case of QCD, we refer to \cite{CV12} when $s_{n+1}(z)=z^{n+1}$ (integer powers) and \cite{GCAK} when $s_{n+1}(z)= z^{n+\nu_0}$ (noninteger powers). 

Since we know the (constant) coefficients $\tK_{ij}$ appearing in the relations (\ref{dsnall}), and the (chosen) coefficients $\alpha_{1j}$ in the relation (\ref{ts1}) are also known (or chosen), the new functions $\ts_{n+1}$ can be found explicitly as linear combinations of $s_{n+k}$ ($k=1,2,\ldots$)
\be
\ts_{n+1}(z) = \sum_{m=0}^{\infty} k_m(n+1) \; s_{n+1+m} \qquad (n=0,1,\ldots),
\label{tss} \ee
which can then be inverted
\be
s_{n+1}(z) = \sum_{m=0}^{\infty} \tk_m(n+1) \; \ts_{n+1+m} \qquad (n=0,1,\ldots).
\label{sts} \ee
We point out that the coefficients $k_m(n+1)$ and $\tk_m(n+1)$ are independent of $z$ and thus independent of $\kappa$.
Specifically, we have
\bes
\label{tssapp}
\bea
\ts_2 &=& \tK_{02} \; s_2 + \cO(s_3),
\label{ts2s2} \\
\ts_3 &=& \frac{1}{2!} \tK_{12} \tK_{02} \; s_3 + \cO(s_4), \quad \ldots
\label{ts3s3} \\
\ts_{n+1} & = & \frac{1}{n!} \tK_{n-1,2} \cdots \tK_{12} \tK_{02} \; s_{n+1} + \cO(s_{n+2}), \qquad {\rm etc.},
\label{tsn1sn1} \eea \ees
i.e., $k_0(n+1) = (1/n!) \tK_{n-1,2} \cdots \tK_{12} \tK_{02}$. The other terms $k_m(n+1)$ ($m \geq 1$) are more complicated and contain also the coefficients $\alpha_{1j}$ appearing in Eq.~(\ref{ts1}).

The sum $\cG(z(\kappa))$, Eq.~(\ref{Go2}), can then be rewritten as
\bes
\label{Go23}
\bea
\cG(z(\kappa)) &=& \sum_{n=0}^{\infty} \cC_n(\kappa) \; s_{n+1}(z(\kappa)),
\label{Gs} \\
&=& \sum_{n=0}^{\infty} \tcC_n(\kappa) \; \ts_{n+1}(z(\kappa))  \equiv \cG_{\ts}(z(\kappa)).
\label{Gts}
\eea \ees
It can then be checked directly that the relations (\ref{tss}) and, consequently, (\ref{sts}), imply that the new coefficients $\tcC_n(\kappa)$ are linear combinations of $\cC_k(\kappa)$ coefficients ($k=n,n-1,\ldots,0$), and vice-versa
\bes
\label{tcCcCall}
\bea
\tcC_n(\kappa) &=& \sum_{s=0}^n \tk_{n-s}(1+s) \; \cC_s(\kappa),
\label{tcCcC} \\
\cC_n(\kappa) &=& \sum_{s=0}^n k_{n-s}(1+s) \; \tcC_s(\kappa).
\label{cCtcC} \eea \ees
This implies that, if we know the first $2 N$ coefficients\footnote{Instead of the even $2 N$, we could refer to any natural number; but in practice, we will need the case of even number $2 N$ for the construction of our approximants.}  $\cC_n(\kappa)$, we also know the first $2 N$ coefficients $\tcC_n(\kappa)$, i.e., we know also the following truncated series 
\be
\cG_{\ts}^{[2 N]}(z(\kappa)) \equiv
\sum_{n=0}^{2 N-1} \tcC_n(\kappa) \; \ts_{n+1}(z(\kappa)). 
\label{G2Nts} \ee
  
The following theorems then hold:

\vspace{0.5cm}

\noindent
{\it Theorem 1 (on $\kappa$-dependence):}
    
The coefficients $\tcC_n(\kappa)$ have the simple (``one-loop'' type) $\kappa$-dependence
\be
\frac{d}{d \ln \kappa} \tcC_n(\kappa) = n \; \tcC_{n-1}(\kappa) \qquad (n=1,2,\ldots).
\label{kapdeptcC} \ee
Specifically, $d \tcC_0/d \ln \kappa =0$.

This theorem can be shown to hold as a consequence of the simple $\kappa$-dependence of the functions $\ts_{n+1}(z(\kappa))$, Eq.~(\ref{dtsn}), and the $\kappa$-independence of the considered quantity $\cG(z(\kappa))$, Eq.~(\ref{kapindep}).

As a direct consequence of this Theorem, the $\kappa$-dependence of the coefficients $\tcC_n(\kappa)$ is a simple polynomial:
\be
\tcC_n(\kappa) = \sum_{k=0}^n \binom{n}{k} \ln^k (\kappa) \; \tcC_{n-k}(1).
\label{tcCnkapexp} \ee

Both Theorem 1 and the relations (\ref{tcCnkapexp}) are proven in Appendix A.

\vspace{0.5cm}

The next step consists in expressing the first $2 N$ coefficients $\tcC_n(\kappa)$ ($n=0,1,\ldots,2 N-1$) by means of $2 N$ new parameters $\tal_j(\kappa)$ and $ h_j(\kappa)$ ($j=1,\ldots,N$) via the following ansatz:\footnote{These relations, and Theorem 4, are formally related with the Baker-Gammel approximants of Ref.~\cite{BGAs} (Sec.~7.2 there), where the functions $\ts_{n+1}(z)$ were the Legendre polynomials $P_{n}(z)$. No similar $\kappa$-dependence of the type of Eq.~(\ref{dtsn}) can be introduced there, though.}
\bea
\sum_{j=1}^N \tal_j(\kappa) \; h_j(\kappa)^n &=& \tcC_n(\kappa) \quad (n=0,1,\ldots, 2 N-1).
\label{2Ngengeom} \eea
Note that this is (for each $n$ separately) a kind of a generalised geometric sequence.
If the first $2 N$ coefficients $\tcC_n(\kappa)$ ($n=0,1,\ldots,2 N -1$) are known, then these $2 N$ relations determine the $2 N$ parameters $\tal_j(\kappa)$ and $h_j(\kappa)$ ($j=1,\ldots,N$). The following theorem determines the $\kappa$-dependence of these $2 N$ parameters:

\vspace{0.5cm}

\noindent
    {\it Theorem 2 (on $\kappa$-dependence):}

    The $2 N$ parameters $\tal_j(\kappa)$ and $h_j(\kappa)$ determined by the $2 N$ relations of Eq.~(\ref{2Ngengeom}) have the following $\kappa$-dependence:
\bea
\frac{d}{d \ln \kappa} \tal_j(\kappa) & = & 0, \quad
\frac{d}{d \ln \kappa} h_j(\kappa) = 1 \qquad (j=1,\ldots,N).
\label{kapdeptalh1} \eea
Specifically, this means that
\bea
\tal_j(\kappa_j) & = & \tal_j, \quad h_j(\kappa) = \ln(\kappa/\kappa_j)
\qquad (j=1,\ldots,N),
\label{kapdeptalh2} \eea
where $\tal_j$ and $\kappa_j$ are $\kappa$-independent constants [$\kappa_j = \exp(-h_j(1))$].

Theorem 2 is proven in Appendix B.

\vspace{0.5cm}

At this point we introduce the definition of the generating function $g_s(z;h)$ of the set of functions $\ts_{n+1}(z)$ ($n=0,1,\ldots$):
\bea
g_s(z; h) & \equiv & \sum_{n=0}^{\infty} h^n \ts_{n+1}(z).
\label{genf} \eea

Now follows the central theorem for our resummation approximants:

\vspace{0.5cm}

\noindent
{\it Theorem 3 (on generating function):}

The generating function defined in Eq.~(\ref{genf}) is
\bea
g_s(z; h) & = & \tcH(z(\kappa_h)),
\label{genfres} \eea
where the function $\tcH \equiv \ts_1$ appears in Eqs.~(\ref{ts1})-(\ref{tsn}), and $z(\kappa_h) = z(\kappa e^{-h})$ [note: $h = \ln(\kappa/\kappa_h)$] is obtained from $z$ by the integration of the ``renormalisation group equation'' (RGE) of Eq.~(\ref{beta})
\be
\frac{d z(\kappa')}{d \ln \kappa'} = \beta(z(\kappa'))
\label{betap} \ee
from $\kappa'_{\rm in} = \kappa$ ($\kappa$ is an arbitrarily chosen value, for which $z(\kappa) = z$) to $\kappa'_{\rm fin}= \kappa \exp(-h)$ ($\equiv \kappa_h$) where we obtain $z(\kappa_h)=z(\kappa e^{-h})$. In practice, this integration is performed either by finding an explicit running coupling solution $z(\kappa')$ of the RGE of Eq.~(\ref{betap}), or by solving the RGE of Eq.~(\ref{betap}) numerically.

The proof of Theorem 3 is in Appendix C.

\vspace{0.5cm}

Finally, the sought-after resummation (approximant) is then the following expression:
\bea
\cG_{\ts}^{[N/N]}(z(\kappa)) & \equiv & \sum_{j=1}^N \tal_j \; \tcH(z(\kappa_j)).
\label{cGNNts} \eea
First, this expression is constructed on the basis of the first $2 N$ coefficients $\cC_n(\kappa)$ ($\leftrightarrow \tcC_n(\kappa)$) ($n=0,1,\ldots, 2 N -1$). Namely, the $2 N$ parameters $\tal_j$ and $\kappa_j$ appearing in this expression were determined by the $2 N$ relations (\ref{2Ngengeom}) and are $\kappa$-independent by Theorem 2, Eqs.~(\ref{kapdeptalh2}). Therefore, this expression is $\kappa$-independent.

The following Theorem then formulates the fact that the expression of Eq.~(\ref{cGNNts}) is a resummation of the truncated series 

\vspace{0.5cm}

\noindent
 {\it Theorem 4 (approximant):}

 The $\kappa$-independent expression $\cG_{\ts}^{[N/N]}(z(\kappa))$, Eq.~(\ref{cGNNts}), approximates the considered sum, Eq.~(\ref{Go1}), or equivalently Eq.~(\ref{Go2})
 \be
 \cG(z(\kappa)) - \cG_{\ts}^{[N/N]}(z(\kappa)) = \cO(\ts_{2 N+1}) \; [= \cO(s_{2 N+1})].
\label{approx2N} \ee
We note that $\cO(\ts_{2 N+1})=\cO(s_{2 N+1})$, due to the relations Eqs.~(\ref{tssapp}). elation (\ref{approx2N}) means that the expression $\cG_{\ts}^{[N/N]}(z(\kappa))$ differs from the truncated series $\cG_{s}^{[2 N]}(z(\kappa))$ [Eq.~(\ref{G2N})] and $\cG_{\ts}^{[2N]}(z(\kappa)$ [Eq.~(\ref{G2Nts})] by terms $\cO(s_{2 N+1})$($=\cO(\ts_{2 N+1})$) which are terms beyond the truncation there. Hence, the expression $\cG_{\ts}^{[N/N]}(z(\kappa))$, Eq.~(\ref{cGNNts}), is really a $\kappa$-independent resummation of the ($\kappa$-dependent) truncated series $\cG_{s}^{[2 N]}(z(\kappa)$ and $\cG_{\ts}^{[N/N]}(z(\kappa))$.

The proof of Theorem 4 is given in Appendix D.

\section{Examples from QCD}
\label{sec:ex}

We summarise here specific examples of such resummations in QCD, either one-loop QCD or general (any $n$-loop) QCD.

\subsection{One-loop QCD}
\label{sec:1lQCD}

For example, in one-loop ($1\ell$) perturbative QCD (pQCD), we can define
\be
z(\kappa) = \beta_0 \; a_{(1\ell)}(\kappa Q^2) = \beta_0  \; a_{(1\ell)}(\mu^2),
\label{1ldef}
\ee
where $\mu^2$ is the (squared) renormalisation scale, $\kappa = \mu^2/Q^2$ is the RScl parameter, $a(\mu^2) \equiv \alpha_s(\mu^2)/\pi$, and $\alpha_s(\mu^2)$ is the strong running coupling parameter; $\beta_0=(11-2 N_f/3)/4$ is the first beta-coefficient of the beta-function for $a(\kappa Q^2)$, and $N_f$ is the effective number of quark flavours. The (squared) spacelike scale $Q^2 \equiv - q^2$ is the fixed physical scale associated with the considered (spacelike) observable ${\cal D}(Q^2)=\cG(z(\kappa))$.
  In that case, we have the (one-loop) RGE $d z(\kappa)/d \ln k = - z(\kappa)^2$, i.e., $\beta(z)=-z^2$. Usually we have the sum $\cG(z(\kappa))$ in the form of a power series
  \be
  \cG(z(\kappa)) = \sum_{n=0}^{\infty} \cC_n(\kappa) \; z(\kappa)^{n+1},
\label{powers}
  \ee
i.e., we have $s_1(z)=z$, and $s_{n+1}(z) = z^{n+1}$ ($n=0,1,2,\ldots$), and in the present one-loop case we have $\ts_{n+1}(z)=s_{n+1}(z)$ ($=z^{n+1}$).  The generating function is a simple [1/1] Pad\'e expression (in $z$)
 \be
 g_s(z;h) = \sum_{n=0}^{\infty} h^n z^{n+1} = \frac{z}{1 - h z},
 \label{genf1l}
 \ee
 and the resummation approximant is a [N/N] Pad\'e
 \be
 \cG_{\ts}^{[N/N]}(z(\kappa)) = \sum_{j=1}^N \tal_j \frac{z}{1 - h_j z},
\label{res1l}
 \ee
where $h_j \equiv \ln(\kappa/\kappa_j)$. Specifically, the fractions appearing in the above Pad\'e approximants are the couplings $\beta_0 a_{(1\ell)}(\kappa_j Q^2)$.

\subsection{$n$-loop QCD}
\label{sec:nlQCD}

 When going from one-loop to any general $n$-loop pQCD, we have $z(\kappa)=\beta_0 a(\kappa Q^2)$, and the beta function is
 \be
 \frac{d z(\kappa)}{d \ln \kappa} = - z(\kappa)^2 \left[ 1 + \frac{\beta_1}{\beta_0^2} z(\kappa) + \frac{\beta_2}{\beta_0^3} z(\kappa)^2 + \ldots \right].
\label{RGEnl}
 \ee
 First we consider the case of a sum with $s_1(z(\kappa)) = z(\kappa)$ [$=\beta_0 a(\kappa Q^2)$], and $s_{n+1}(\kappa) = z(\kappa)^{n+1}$, i.e, the power series of the form of Eq.~(\ref{powers}). Then the redefinitions described in Sec.~\ref{sec:res} lead to the new set of functions
 \be
 \ts_{n+1}(z(\kappa)) = \frac{(-1)^n}{n!} \left( \frac{d}{d \ln \kappa} \right)^n z(\kappa) \equiv \beta_0^{n+1} \ta_{n+1}(\kappa Q^2), \quad (n=0,1,\ldots)
 \label{tsnl}
 \ee
 and the resummation approximant is
 \be
 \cG_{\ts}^{[N/N]}(z(\kappa)) = \sum_{j=1}^N \tal_j \; z(\kappa_j) =
\beta_0 \sum_{j=1}^N \tal_j \; a(\kappa_j Q^2).
\label{resnl}
\ee
We point out that the values $\beta_0 a(\kappa_j Q^2) = z(\kappa_j)$ are obtained by integrating the RGE (\ref{RGEnl}) from $\kappa$ to $\kappa_j$, either analytically or numerically.

Yet another possibility (in $n$-loop pQCD) is to have as the first term in the observable ${\cal D}(Q^2) \equiv \cG(z(\kappa))$ a noninteger power of the coupling $a(\kappa Q^2)$, namely $s_1(z(\kappa)) = \beta_0^{\nu_0} a(\kappa Q^2)^{\nu_0} = z(\kappa)^{\nu_0}$ ($0 < \nu_0 < 1$), and $s_{n+1}(z(\kappa)) = z(\kappa)^{\nu_0+n}$ (noninteger powers). In that case, it is convenient to redefine $\ts_1(\kappa) = s_1(\kappa) + \alpha_{12} s_2(\kappa) + \ldots$ [see Eq.~(\ref{ts1}), we refer to our recent previous work \cite{JPG2026}] with specific nonzero coefficients $\alpha_{1j}$, so that $\ts_1(\kappa) = \beta^{\nu_0} \ta_{\nu_0}(\kappa Q^2)$, where $\ta_{\nu_0}(\kappa Q^2)$ is a generalised logarithmic derivative of $a(\kappa Q^2)$ of order $\nu_0$ \cite{GCAK}. Then, $\ts_{n+1}(\kappa) = \beta_0^{\nu_0 + n} \ta_{\nu_0+n}(\kappa Q^2)$ is constructed by Eq.~(\ref{tsn}), and the resummation approximant is
 \be
 \cG_{\ts}^{[N/N]}(z(\kappa)) = \sum_{j=1}^N \tal_j \; z(\kappa_j) =
\beta_0^{\nu_0} \sum_{j=1}^N \tal_j \; \ta_{\nu_0}(\kappa_j Q^2).
\label {resnlnu0}
\ee
The problem of Landau singularities in these couplings $\ts_{n+1}(\kappa) = \beta_0^{\nu_0 + n} \ta_{\nu_0+n}(\kappa Q^2)$, which represent a practical obstacle to the evaluations (\ref{resnl}) and (\ref{resnlnu0}), is avoided by working with couplings $\beta_0^{\nu_0 + n} \tA_{\nu_0+n}(\kappa Q^2)$ that are free from those singularities (i.e., are holomorphic couplings in the generalised spacelike regime), cf.~\cite{GCAK}.
We also refer to our recent previous works \cite{JPG2026,EPJC2026}.

\section{Conclusions}
\label{sec:concl}

We considered physical quantities $\cG(z)$ that are expressed as an expansion, $\cG(z)=\sum \cC_n s_{n+1}(z)$, in certain linearly independent functions $s_{n+1}(z)$ ($n=0,1,\ldots$), and where $z$ can be interpreted as a coupling. These series can be either convergent or aymptotically divergent. We assumed that the considered sum is invariant under variation of an auxiliary parameter $\kappa$ that can presumably often be interpreted as an ultraviolet cutoff scale (renormalisation scale) parameter of an effective theory framework in which the mentioned series is calculated. We assumed that the ``running'' coupling $z(\kappa)$ has a general $\kappa$-dependence characterised by a (multiply differentiable) beta-function $\beta(z(\kappa))$. Further, the mentioned functions $s_{n+1}(z(\kappa))$ were assumed to have a rather general form of a ``hierarchical'' $\kappa$-dependence, i.e.,  $[d s_{n+1}(z(\kappa))/(d \ln \kappa)] = \cO(s_{n+2})$. Under these assumptions, we constructed an algorithm that leads us to approximants $\cG_{\ts}^{[N/N]}(z(\kappa))$ based on the knowledge of truncated series (knowledge of the first $2 N$ terms of the series). Although the truncated series are $\kappa$-dependent (due to truncation), the resummation approximants  $\cG_{\ts}^{[N/N]}(z(\kappa))$ are by construction $\kappa$-independent, i.e., they correctly reflect the $\kappa$-independence of the full quantity $\cG(z)$ (whose value is in practice not exactly known). Furthermore, the constructed approximants $\cG_{\ts}^{[N/N]}(z(\kappa))$ fulfill the basic property of the $2 N$-order approximants, namely: When they are expanded in the functions $s_{n+1}(z)$, they reproduce the first $2 N$ terms of the sum on which these approximants are based.

After the mentioned general construction, we presented some specific cases of application of this approach in Quantum Chromodynamics (QCD) of strong interactions. In these specific (QCD) cases, it was shown in some of our previous works that the sequence $\cG_{\ts}^{[N/N]}(z(\kappa))$ over increasing $N$ is always numerically convergent if we use for $z(\kappa)$ the versions of the (QCD) coupling that are free from Landau singularities. This convergence occurs in spite of the fact that the original series is asymptotically divergent.

We intend to apply this algorithm for resummation of truncated series that appear also in areas of physics outside the high energy physics.

\appendix

\section{Proof of Theorem 1}
\label{app:T1}

To prove the statement of Eq.~(\ref{kapdeptcC}), we proceed in the following way. The $\kappa$-independence of the considered quantity $\cG(z(\kappa))$, Eq.~(\ref{kapindep}), and the sum form Eq.~(\ref{Go2}) of that quantity, imply
\bes
\label{T1.1}
\bea
\frac{d}{d \ln \kappa} \cG(z(\kappa)) & = &
\frac{d}{d \ln \kappa} \sum_{n=0}^{\infty} \tcC_n(\kappa) \; \ts_{n+1}(z(\kappa))
\label{T1.1a} \\
& = & \left( \frac{d \tcC_0(\kappa)}{d \ln \kappa} \right) \ts_1 +
\left( \frac{d \tcC_1(\kappa)}{d \ln \kappa} \ts_2 + \tcC_0(\kappa) \frac{d \ts_1}{d \ln \kappa} \right) + \ldots
\nonumber\\ && +
\left( \frac{d \tcC_n(\kappa)}{d \ln \kappa} \ts_{n+1}+\tcC_{n-1}(\kappa)\frac{d \ts_n}{d \ln \kappa} \right) + \ldots = 0.
  \label{T1.1b}
\eea \ees

When we then take into account the relations (\ref{dtsn}) and the linear independence of $\ts_{n+1}$ functions, we obtain immediately
\bes
\label{T1.2}
\bea
\ts_{n+1} \left(\frac{d \tcC_n(\kappa)}{d \ln \kappa} - n \; \tcC_{n-1}(\kappa) \right) &=& 0 \; \Rightarrow
\label{T1.2a}
\\
\frac{d \tcC_n(\kappa)}{d \ln \kappa} &=& n \; \tcC_{n-1}(\kappa) \quad (n=0,1,2\ldots).
\label{T1.2b} \eea \ees
Specifically, for $n=0$ we have $\tcC_0$ independent of $\kappa$.
Eq.~(\ref{T1.2b}) proves Theorem 1.

It can be checked immediately that the expression (\ref{tcCnkapexp}) for $\tcC_n(\kappa)$ as a function of $\kappa$ is the solution to the relations (\ref{T1.2b}); namely, the expression (\ref{tcCnkapexp}) fulfills those relations because of the identity
\be
\binom{n}{k+1} (k+1) = \binom{n-1}{k} n.
\label{bin} \ee
When $\kappa=1$, the expression (\ref{tcCnkapexp}) is obviously true; and for $n=0$ is is obviously true as well. Hence, it is true for any (positive) $\kappa$.

\section{Proof of Theorem 2}
\label{app:T2}

To prove the statement of Eq.~(\ref{kapdeptalh1}), we proceed in the following way. The relations Eq.~(\ref{2Ngengeom}) for $\kappa=1$, and with $n \mapsto n-k$, have the form:
\bea
\sum_{j=1}^N \tal_j(1) \; h_j(1)^{n-k} &=& \tcC_{n-k}(1),
\label{2Ngengeom1} \eea
for $k=0,\ldots,n$ and $n=0,1,\ldots,2 N -1$. For a given $N$ and $n$, we now multiply each of these equations by $\binom{n}{k} \ln^k(\kappa)$ and sum over $k=0,\ldots,n$, leading to
\bea
\sum_{j=1}^N \tal_j(1) \sum_{k=0}^n \binom{n}{k} \ln^k(\kappa) \; h_j(1)^{n-k} & = &
\sum_{k=0}^n \binom{n}{k} \ln^k(\kappa) \; \tcC_{n-k}(1). \qquad (n=0,\ldots, 2 N - 1).
\label{2Ngengeom2} \eea
On the left-hand side of this equation, the sum over $k$ is the power $(h_j(1)+\ln \kappa)^n$.
The right-hand side of this equation is $\tcC_n(\kappa)$, by Eq.~(\ref{tcCnkapexp}). Consequently, the left-hand side of Eq.~(\ref{2Ngengeom2}) is equal to the left-hand side of the relations Eq.~(\ref{2Ngengeom}). Therefore, we have
\bea
\sum_{j=1}^N \tal_j(1) \; (h_j(1)+\ln \kappa)^n = 
\sum_{j=1}^N \tal_j(\kappa) \; h_j(\kappa)^n \qquad (n=0,\ldots, 2 N - 1).
\label{2Ngengeom3} \eea
Comparing the $n$-dependence of the left-hand and right-hand expressions in this identity, we deduce
\bea
\tal_j(\kappa) = \tal_j(1); \qquad h_j(\kappa)=h_j(1)+\ln \kappa.
\label{QEDT2} \eea
This proves the relations Eq.~(\ref{kapdeptalh1}), i.e., Theorem 2.
The expression $h_j(1)$ is rewritten by our conventions as $-\ln \kappa_j$, i.e., $h_j(\kappa)=\ln(\kappa/\kappa_j)$, cf.~Eq.~(\ref{kapdeptalh2}), where $\kappa_j$ is $\kappa$-independent.

\section{Proof of Theorem 3}
\label{app:T3}

The statement of Theorem 3 is in Eq.~(\ref{genfres}). In order to prove it, we
recall the definition Eq.~(\ref{genf}) of the generating function $g_s$. Using in this definition and the expressions of Eq.~(\ref{tsn}) for the functions $\ts_{n+1}$ in terms of $\ts_1 \equiv \tcH$, we obtain
\bea
g_s(z; h) &\equiv& \sum_{n=0}^{\infty} h^n \ts_{n+1}(z) =
\sum_{n=0}^{\infty} h(\kappa)^n \frac{(-1)^n}{n!} \left( \frac{d}{d \ln \kappa} \right)^N
\tcH(z(\kappa)),
\label{T3.1} \eea
where $\kappa$ has an arbitrary chosen value and $z(\kappa) \equiv z$ and $h(\kappa) \equiv h$. We recall that $\tcH(z) \equiv \ts_1(z)$. The right-hand side of the above equation is the Taylor series of the function $f(x) = f(\ln \kappa)$ ($= \tcH(z(\kappa))$), giving us the function $f(\ln \kappa - h(\kappa))$. With the chosen $\kappa$, we can rewrite the value of $h (= h(\kappa)) = \ln(\kappa/\kappa_h)$, or equivalently, $\kappa_h=\kappa e^{-h}$. Therefore, the argument in the mentioned Taylor sum $f(\ln \kappa - h(\kappa))$ is: $\ln \kappa - h(\kappa)=\ln \kappa_h$, and the Taylor sum is reduced to $f(\ln \kappa_h)$, which is equal by definition of $f$ to: $f(\ln \kappa_h)=\tcH(z(\kappa_h))$. Therefore, the expression Eq.~(\ref{T3.1}) is rewritten as
\be
g_s(z; h) = \tcH(z(\kappa_h)),
\label{T3.2} \ee
where $z \equiv z(\kappa)$ ($\kappa$ is arbitrary, chosen) and $z(\kappa_h)=z(\kappa e^{-h})$. This proves Theorem 3.

In practice, the value of $z(\kappa_h)$ is obtained by integrating the RGE Eq.~(\ref{betap}) from $\kappa'_{\rm in}=\kappa$ (where $z(\kappa') = z(\kappa) \equiv z$) to $\kappa'_{\rm fin}=\kappa e^{-h}$ (where $z(\kappa') = z(\kappa e^{-h})$). The integration of the differential equation (\ref{betap}) is either performed analytically if possible, or numerically.

\section{Proof of Theorem 4}
\label{app:T4}

The relation Eq.~(\ref{approx2N}) uses the expression (\ref{cGNNts}) for the approximant $\cG_{\ts}^{[N/N]}(z(\kappa))$, which contains the $2 N$ parameters $\tal_j$ and $\kappa_j$ obtained from the first $2 N$ coefficients $\tcC_n(\kappa)$ ($n=0,\ldots, 2 N -1$) via the $2 N$ relations (\ref{2Ngengeom}) [cf.~also Eqs.~(\ref{kapdeptalh2}) of Theor.~2].

In order to prove the ``approximation'' Theorem 4, Eq.~(\ref{approx2N}), we proceed step-by-step in the following way, using the mentioned relations and definitions:
\bes
\label{PrT4}
\bea
\lefteqn{
\cG(z(\kappa)) - \cG_{\ts}^{[N/N]}(z(\kappa)) = \left[
  \sum_{n=0}^{2 N -1} \tcC_n(\kappa) \; \ts_{n+1}(z(\kappa)) + \cO(\ts_{2 N+1}) \right]
- \sum_{j=1}^N \tal_j \; \tcH(z(\kappa_j))
\label{PrT4.a}
} \\
& = &
\left[
\sum_{n=0}^{2 N -1} \sum_{j=1}^N \tal_j \; h_j(\kappa)^n \ts_{n+1}(z(\kappa)) -
\sum_{j=1}^N \tal_j \; g_s(z(\kappa),h_j(\kappa))
\right] + \cO(\ts_{2 N + 1})
\label{PrT4.b} \\
& = &
\left[
\sum_{n=0}^{\infty} \sum_{j=1}^N \tal_j \; h_j(\kappa)^n \ts_{n+1}(z(\kappa)) -
\sum_{j=1}^N \tal_j \; g_s(z(\kappa),h_j(\kappa))
\right] + \cO(\ts_{2 N + 1})
\label{PrT4.c} \\
& = &  \sum_{j=1}^N \tal_j \left[ \sum_{n=0}^{\infty} h_j(\kappa)^n \ts_{n+1}(z(\kappa)) - g_s(z(\kappa),h_j(\kappa))
    \right]
  + \cO(\ts_{2 N + 1})
 \label{PrT4.d}
 \eea \ees 

In Eq.~(\ref{PrT4.a}) we used the definition (\ref{cGNNts}) of the approximant $\cG_{\ts}^{[N/N]}(z(\kappa)$. In Eq.~(\ref{PrT4.b}) we reexpressed the coefficients $\tcC_n(\kappa)$ according to the relations (\ref{2Ngengeom}) together with Eq.~(\ref{kapdeptalh2}) of Theorem 2, and Theorem 3 [Eq.~(\ref{genfres})], keeping in mind that $h_j(\kappa)=\ln(\kappa/\kappa_j)$. In Eq.~(\ref{PrT4.c}) we just replaced the upper bound in the summation over $j$ from $(2 N - 1)$ to $\infty$, which is formally allowed because of the term $\cO(\ts_{2 N + 1})$ at the end of the expression. Finally, in Eq.~(\ref{PrT4.d}) we exchanged the order of summation over $n$ and $j$. In this last expression we see that in the sum over $j$ each term in the brackets is exactly zero, according to the definition Eq.~(\ref{genf}) of the generating function $g_s$. Therefore, the entire expression is $\cO(\ts_{2 N + 1})$ , which is also equal to $\cO(s_{2 N+1})$ according to the relations (\ref{tssapp}). This concludes the proof of Theorem 4.


\begin{thebibliography}{9}

\bibitem{RespQCDa}
%\bibitem{Cvetic:1997ca}
  G.~Cveti\v{c},
  ``Renormalization scale invariant continuation of truncated QCD (QED) series: an analysis beyond large-$\beta_0$ approximation,''
 Nucl. Phys. B \textbf{517} (1998), 506-520
doi:10.1016/S0550-3213(98)00112-6
[arXiv:hep-ph/9711406 [hep-ph]];
%bibitem{Cvetic:1997qm}
%  G.~Cvetic,
  ``Improvement of the method of diagonal Pad\'e approximants for perturbative series in gauge theories,''
Phys. Rev. D \textbf{57} (1998), R3209-R3213
doi:10.1103/PhysRevD.57.R3209
[arXiv:hep-ph/9711487 [hep-ph]].


\bibitem{RespQCDb}
%\bibitem{Cvetic:1998zm}
  G.~Cveti\v{c} and R.~K\"ogerler,
  ``Towards a physical expansion in perturbative gauge theories by using improved Baker-Gammel approximants,''
Nucl. Phys. B \textbf{522} (1998), 396-410
doi:10.1016/S0550-3213(98)00230-2
[arXiv:hep-ph/9802248 [hep-ph]].

 \bibitem{GardiPA}
%\bibitem{Gardi:1996iq}
  E.~Gardi,
  ``Why Pade approximants reduce the renormalization scale dependence in QFT?,''
 Phys. Rev. D \textbf{56} (1997), 68-79
doi:10.1103/PhysRevD.56.68
[arXiv:hep-ph/9611453 [hep-ph]].

  
\bibitem{ResAQCDa} 
%\bibitem{Cvetic:2011yr} 
  G.~Cveti\v{c} and R.~K\"ogerler,
  ``Applying generalized Pad\'e approximants in analytic QCD models,''
Phys. Rev. D \textbf{84} (2011), 056005
doi:10.1103/PhysRevD.84.056005
[arXiv:1107.2902 [hep-ph]].

\bibitem{ResAQCDb} 
%\bibitem{Cvetic:2012pw} 
  G.~Cveti\v{c} and C.~Villavicencio,
  ``Operator Product Expansion with analytic QCD in tau decay physics,''
Phys. Rev. D \textbf{86} (2012), 116001
doi:10.1103/PhysRevD.86.116001
[arXiv:1209.2953 [hep-ph]].

  
\bibitem{JPG2026}
%\bibitem{Ayala:2025yjy}
C.~Ayala, G.~Cveti{\v{c}} and R.~K{\"o}gerler,
``Renormalon-based resummation for spacelike and timelike QCD quantities whose perturbation expansion has general form,''
J. Phys. G \textbf{53} (2026) no.2, 025005
doi:10.1088/1361-6471/ae39f3
[arXiv:2509.09042 [hep-ph]].
  
  \bibitem{GCAK}
%\bibitem{Cvetic:2011ym}
G.~Cveti\v{c} and A.~V.~Kotikov,
``Analogs of Noninteger Powers in General Analytic QCD,''
J. Phys. G \textbf{39} (2012), 065005
doi:10.1088/0954-3899/39/6/065005
[arXiv:1106.4275 [hep-ph]];
 in the first line of Eq.~(A.11) there is a typo, a sign is missing, the correct equation is ${\tilde k}_1(\nu)=-k_1(\nu)$.

\bibitem{CV12}
%\bibitem{Cvetic:2006mk}
  G.~Cveti\v{c} and C.~Valenzuela,
  ``An approach for evaluation of observables in analytic versions of QCD,''
J. Phys. G \textbf{32} (2006), L27
doi:10.1088/0954-3899/32/6/L01
[arXiv:hep-ph/0601050 [hep-ph]].
%\bibitem{Cvetic:2006gc}
%G.~Cveti\v c and C.~Valenzuela,
  ``Various versions of analytic QCD and skeleton-motivated evaluation of
 observables,''
Phys. Rev. D \textbf{74} (2006), 114030
[erratum: Phys. Rev. D \textbf{84} (2011), 019902]
doi:10.1103/PhysRevD.74.114030
[arXiv:hep-ph/0608256 [hep-ph]].

\bibitem{BGAs}
%\bibitem{Baker:1981ft}
G.~A.~Baker, Jr., and P.~Graves-Morris,
``Pad\'e Approximants,''
2nd Edition, Encyclopedia of Mathematics and Its Applications, Edited by G.~C.~Rota, Volume 59, Cambridge Univ. Press, 1996
  
\bibitem{EPJC2026}
 %\bibitem{Ayala:2026anz}
C.~Ayala and G.~Cveti\v{c},
``Renormalon-based resummation for B(D) mesons,''
Eur. Phys. J. C \textbf{86} (2026) 1186 (16 pp)
doi:10.1140/epjc/s10052-026-16480-8
[arXiv:2605.06996 [hep-ph]].
 
\end{thebibliography}
\end{document}